# Gravitational collapse and particle production on FLRW spherically symmetric metric

S. R. G. Trevisani

*Departamento de Astronomia, Universidade de São Paulo 1226,*
*Rua do Matão, São Paulo, SP 05508-900, Brazil*
*strevisanijr@usp.br*

We discuss the gravitational collapse of a spherically symmetric massive core in which the fluid component is suffering the influence of particle creation due to the temporal evolution of the system's gravity. The influence of the creation rate in the collapsing core is quantified by a phenomenological $\alpha$-parameter as predicted by dimensional arguments. For all reasonable values of this free parameter, we find that the creation increases the collapsing time, but it cannot prevent the formation of a singular point. The condition for the generation of a black hole is closely related to the creation's rate whose parameter is constrained by $\alpha > -1 + 2/[3(1 + \omega)]$, where $\omega$ is the barotropic parameter defining the equation of state.

## 1. Introduction

The action of dissipative mechanisms is associated with the manifestation of pressure terms on the Energy–Momentum Tensor (EMT). These terms are linked, among other things, to gravitational collapses as well as to the expansion of the *Cosmos* itself.[1]

In this connection a macroscopic cosmological description of matter creation (a dissipative mechanism) due to the time varying of gravitational Universe's field was first proposed by Prigogine and coworkers based on the nonequilibrium thermodynamics of "open" systems.[2,3] Their results were further discussed and generalized by some authors through a manifestly covariant formulation[4] and also applied to cosmology.[5]

With the emergence of the $\Lambda$CDM (or cosmic concordance) cosmology,[1] many matter creation models were investigated as a possibility to unify the so-called "dark sector". In this scenario, the accelerating stage of the Universe at all phases (early and late time inflation) would be a consequence of the new negative creation pressure term, presumably of quantum/kinetic origin. In other words, the creation pressure term provides the “back-reaction” effect responsible for sustaining an accelerating regime due to the matter creation process.[6–8]

In principle, another important process which may have some influence on the cosmic evolution is related to the formation of Black Holes (BHs). In this context, it seems interesting to examine the possible influence of the matter creation rate $\Gamma$ on the “Cosmic Censorship Hypothesis” (CCH), as well as on the nature of the singularity. In its weak form, it should be recalled that such a conjecture eliminates the occurrence of naked singularities in the spherical gravitational collapse, whereas its strong version states that all singularities in any realistic spacetime are never visible to a distant observer because they are hidden behind an event horizon.[9] Since the earlier counterexample to the CCH discussed by Papapetrou,[10] the emergence of naked singularities or BHs has been intensively investigated in the literature, including the effect of different material components.[11]

In this paper, the formation of BHs (and naked singularities) during the gravitational collapse of a single fluid endowed with matter creation processes is discussed. For given initial conditions, the equations describing the evolution of the imperfect simple fluid are analytically solved. In addition, in order to investigate the different roles played by the matter equation of state (EoS) during core collapse, special attention has been dedicated to dust and radiation cases. The formation of the BHs here is simply identified with the development of apparent horizons before the formation of the singularity. As we shall see, the presence of a matter creation rate as modeled here increases the collapsing time, but under certain conditions it cannot prevent the formation of BHs. Our results also suggest that the CCH conjecture (at least in its weak form) is generically violated in the presence of a matter creation rate due to the formation of naked singularities.

## 2. Cosmology, Thermodynamics and Particle Creation

In general, a finite spherically symmetrical matter distribution corresponds to a system in which the material density depends on the radial coordinate. Its spacetime is divided into three different regions: the interior, the exterior and the boundary of the collapsing core surface $\Sigma$. Let us assume that the interior of the massive core is homogeneous and isotropic: a particular case of the Oppenheimer–Snyder geometry.[12] This means that the geometry of spacetime inside the core can be approximated by the flat Friedmann–Lemaître–Robertson–Walker (FLRW) metric[13]

$$ds^2 = dt^2 - a^2(t)(dr^2 + r^2 d\Omega^2), \tag{1}$$

where $a(t)$ is the scale factor and

$$d\Omega^2 \equiv d\theta^2 + \sin^2\theta d\phi^2. \tag{2}$$

Broadly speaking, considering the creation, a thermodynamic system then in equilibrium, described completely in terms of $T^{\mu\nu}_{(0)}$, is disturbed. This disturbance is implemented by adding an “out-of-equilibrium” term, $\Delta T^{\mu\nu}$, which may be defined as

$$T^{\mu\nu} = (\rho + P)U^{\mu}U^{\nu} - Pg^{\mu\nu} + \Delta T^{\mu\nu}, \tag{3}$$

where $(\rho, P)$ are the energy density and pressure of the material fluid component in thermodynamical equilibrium.

In accordance with the conditions (i) of homogeneity and isotropy of space and (ii)

$$U_0 U_0 T^{00} \equiv \rho, \tag{4}$$

the term of correction $\Delta T^{\mu\nu}$ can be formulated (in covariant formalism) as[14]

$$\Delta T^{\mu\nu} = P_c(U^{\mu}U^{\nu} - g^{\mu\nu}). \tag{5}$$

The conservation of the modified EMT leads to

$$U_{\mu}T^{\mu\nu}_{;\nu} = 0 \Rightarrow \dot{\rho} + (\rho + P + P_c)\Theta = 0, \tag{6}$$

where an overdot means time differentiation and $P_c$ is called creation pressure.

Local equilibrium principle also implies that the thermodynamic functions ($n$, $\sigma$, $\rho$, $P$), where $n$ is the particle number density; $\sigma$ the specific entropy and $\rho$ the total density energy and $P$ the pressure, are related by the so-called Gibbs law

$$\dot{\rho} = (\rho + P)\left(\frac{\dot{n}}{n}\right) + nT\dot{\sigma}. \tag{7}$$

At this point, it is worth noticing that Prigogine and collaborators[2] introduced the creation pressure based on the thermodynamic of “open” systems. However, in Ref. 4 it was shown that such a condition is equivalent to fix in above equation $\dot{\sigma} \equiv 0$. More recently, through a larger framework,[14,15] it was found that such a condition is equivalent to imposing $\Gamma_N = \Gamma_S \equiv \Gamma$, where $\Gamma_N$ and $\Gamma_S$ denote the creation rates of particles and entropy, respectively. Henceforth, we consider only the “adiabatic” case.

In the presence of a gravitational particle source, the thermodynamical balance equation for the particle current density ($N^{\mu} \equiv nU^{\mu}$) becomes

$$N^{\mu}_{;\mu} = \dot{n} + n\Theta \equiv n\Gamma, \tag{8}$$

with the “expansion rate” $\Theta$ being

$$U^{\mu}_{;\mu} = \frac{1}{\sqrt{a^6}} \frac{\partial}{\partial t}(a^3 U^0) = 3H \equiv \Theta \tag{9}$$

and where $\Gamma$ is the particle production rate ($\dim[\Gamma] = time^{-1}$).

Finally, by inserting (8) in (7) and combining the result with (6), it follows that

$$P_c = -(\rho + P)\frac{\Gamma}{\Theta} \,. \tag{10}$$

## 3. Collapsing Spherical Star with A Creation Component

Let us now consider the gravitational collapse of a spherically symmetric massive core of a star (with finite thickness). It is worth reiterating here that this configuration is described by approximating the collapsing core using the homogeneous and isotropic FLRW metric. It will also assumed that the massive core medium is formed by a single imperfect fluid: a material component (with energy density $\rho$ and isotropic pressure $P$) containing an extra term $P_c$ due to the cosmic creation of particles. In this framework, the modified FLRW equations can be written as

$$\rho = 3M_P^2 H^2, \tag{11}$$

$$P + P_c = -M_P^2 (2\dot{H} + 3H^2), \tag{12}$$

where $M_P \equiv (8\pi G)^{-1/2}$ is the reduced Planck's mass and $P \equiv \omega\rho \neq 0$: i.e. the equilibrium pressure that satisfies the barotropic EoS ($0 \leq \omega \leq 1$).

An important point to keep in mind here is that the presence of the creation pressure in this macroscopic description is not the result of collisional processes as happens, for instance, with the bulk viscosity mechanism (see the first reference in Ref. 5 for a discussion about the difference between bulk viscosity and matter creation).

Now, by considering the EoS $P = \omega\rho$ in (10), we are left with

$$P_c = -(1 + \omega)\rho\frac{\Gamma}{3H} \equiv -\alpha(1 + \omega)\rho > 0, \tag{13}$$

where $\alpha$ is a dimensionless constant parameter defining the cosmological matter creation rate Therefore, in this model

$$\Gamma = 3\alpha H \tag{14}$$

(note that the factor 3 below was added for mathematical convenience).

Now, by considering that $H(t) < 0$ during the collapsing process, and recalling that for creation process $\Gamma = \Gamma(t) > 0$, these conditions together imply that the sign of $\alpha$ must be negative. In what follows we consider that $\alpha$ is always constrained on the interval

$$-1 \leq \alpha < 0. \tag{15}$$

This consideration constitutes the essential (technical) difference between the present work and Ref. 16 in that the exclusive consequence of the collapse of a time-dependent (also strictly positive) pressure term is taken into account. This condition is respected by implementing the cosmological constant $\Lambda$ as a function of time: $\Lambda = \Lambda(H) = \Lambda(t)$.

By combining Friedmann's equations (11) and (12), it is easy to show that the differential equation driving the scale factor reads

$$\Rightarrow \frac{\ddot{a}}{a} + \left[\frac{3}{2}(1 + \omega)(1 + \alpha) - 1\right] H^2 = 0 \tag{16}$$

whose solution can be readily obtained by assuming a power law $[a(t) \propto t^m]$. One finds

$$a(t) = a(0)\left[1 - \frac{3}{2}(1 + \omega)(1 + \alpha)H_{\mathrm{i}}t\right]^{2/[3(1+\omega)(1+\alpha)]}, \tag{17}$$

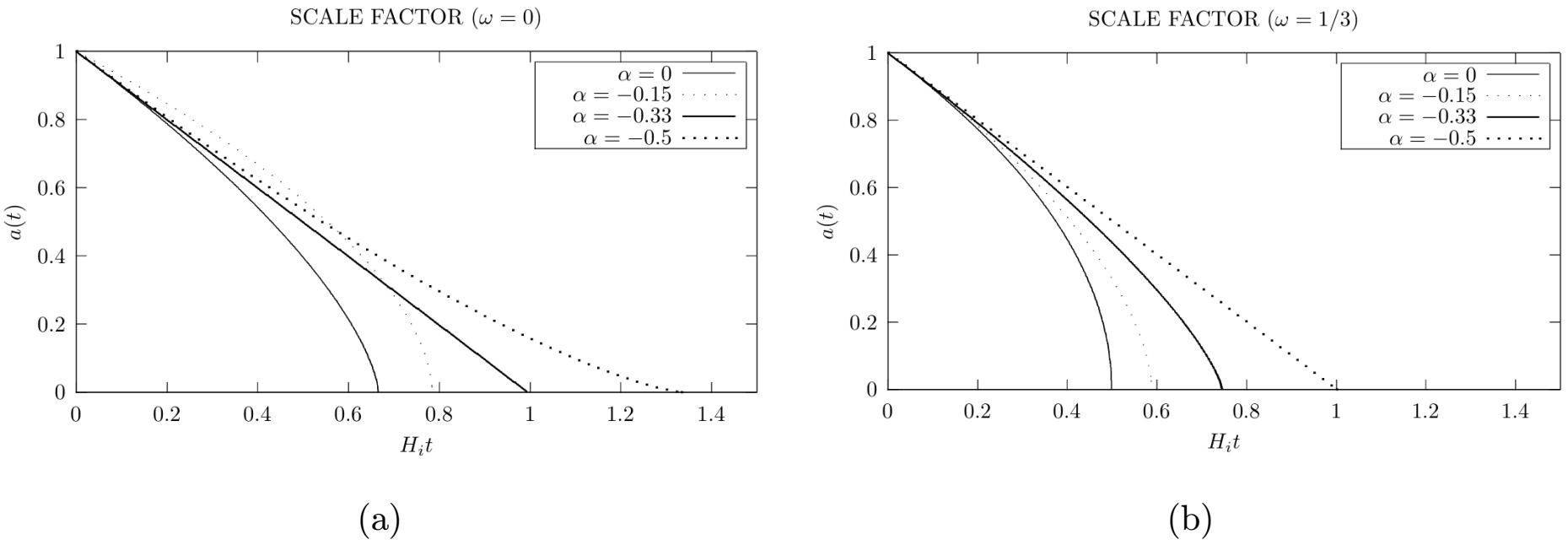

Fig. 1. (a) Evolution of the scale factor $a(t)$ for the collapsing system only with dust ($\omega = 0$) and his creation. The overall effect of the creation component is, proportionally to $-\alpha$, to increase the time of collapse — i.e. when $a(t_c) = 0$ — with respect to a pure fluid medium (when $\alpha = 0$). (b) Same evolution of the scale factor $a(t)$ for the collapsing system but now only with radiation ($\omega = 1/3$) and his creation.

where $H_{\mathrm{i}} \equiv -H(0) > 0$. So that the collapse time $t_C$ [the one in which $a(t) = 0$] becomes

$$t_C(\alpha) = \frac{2}{3} \frac{H_{\mathrm{i}}{}^{-1}}{(1 + \omega)(1 + \alpha)}. \tag{18}$$

As should be expected, for any value of $\alpha < 0$ on the assumed interval, the collapsing time with creation increases in comparison with the case $\alpha = 0$.

Now, let us consider the graphs representing the behavior of $a(t)$ as a function of $H_0 t$ (see Fig. 1) for dust and radiation. These images show that the smaller the value of $\alpha$, the longer the collapse time will be.

As it appears, the modulus of the initial collapsing Hubble function, $H_{\mathrm{i}}$, sets the time scale to reach the singularity. Note that in the limiting case $\alpha \to -1$, the collapsing time $t_C \to +\infty$ and the model is nonsingular (pure de Sitter vacuum).

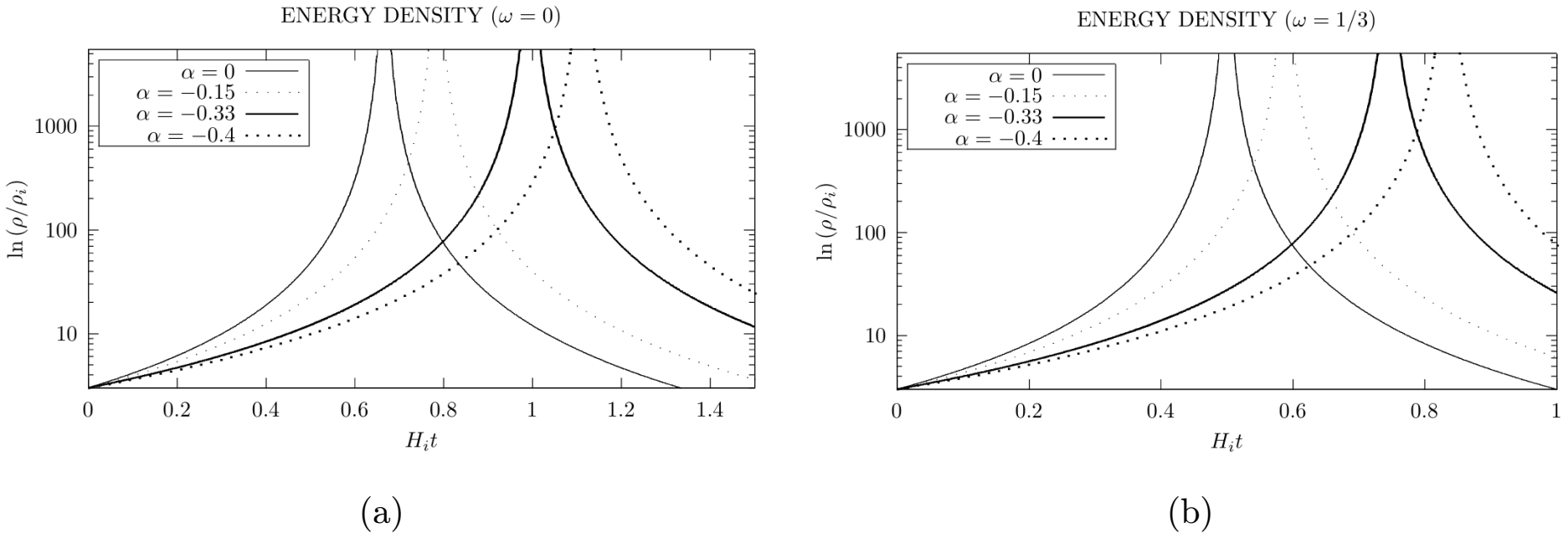

Fig. 2. (a) Graphs relating energy collapse to dust ($\omega = 0$) in the scenario with creation. (b) Evolution of the total energy density $\rho$. In the first panel we display the total density for a system of dust ($\omega = 0$) plus a creation component as a function of the dimensionless time. In the second panel we show the same plot, but now for a radiation fluid ($\omega = 1/3$) with creation. For both cases, the evolution is heavily dependent on the value of the parameter $\alpha$.

The Hubble's role in collapse takes the form

$$H(t) = \frac{-H_{\mathrm{i}}}{1 - \frac{3}{2}(1+\omega)(1+\alpha)H_i t}\,, \tag{19}$$

agreeing with the expected $\dot{a}(t) < 0$ at $t = 0$.

Combining the last with the (11)

$$3M_P^2 H^2 = \rho \equiv \frac{3\rho_i}{\left[1 - \frac{3}{2}(1+\omega)(1+\alpha)H_i t\right]^2} \tag{20}$$

from where the relationship outlined in Fig. 2 is established: the energy density $\rho$ diverges during collapse both to dust or radiation for four different values to $\alpha$.

## 4. Apparent Horizon and Time of Collapse: Formation of Black Holes

It is well known that a collapsing massive core forms a BH when an apparent horizon is developed inside it,[16] and, therefore, there exists a moment $t_C$ at which the whole core collapses inside this apparent horizon — i.e. before the moment $t_\Sigma$ of his formation ($t_\Sigma/t_C < 1$).

In the FLRW spacetime, the observers describing the behavior of the matter fields are comoving with the fluid volume elements. This means that we can define a constant geometrical radius for the surface $\Sigma$ defined as dividing the star interior from the exterior, namely $r_\Sigma$.

Let

$$R(t,r) \equiv a(t)r \quad \text{and} \quad R(t) \equiv a(t)r_\Sigma; \tag{21}$$

so that

$$ds_\Sigma^2 \equiv dt^2 - R^2(t)d\Omega^2 \tag{22}$$

which will be the final object of the star collapse process is closely related to the emerging apparent horizon which must be formed before the collapsing time; that is, when the real singular point is attained. Apparent horizons are spacelike surfaces with future point converging null geodesics on both sides of the surface. For an initially untrapped star, when the apparent horizon appears before the singularity, one may say that a BH is formed; otherwise, a naked singularity is the final stage of the collapse.

From Ref. 16 the validity is known, for the delimitation of apparent horizons of collapsing stars, of the relationship

$$\dot{R} = 1 = R_i H_i \times \left[1 - \frac{3}{2}(1+\omega)(1+\alpha)H_{\mathrm{i}} t_\Sigma\right]^{[2-3(1+\omega)(1+\alpha)]/3(1+\omega)(1+\alpha)}, \tag{23}$$

where $t_\Sigma$ is the instant at which the formation of the (apparent) horizon in question occurs.

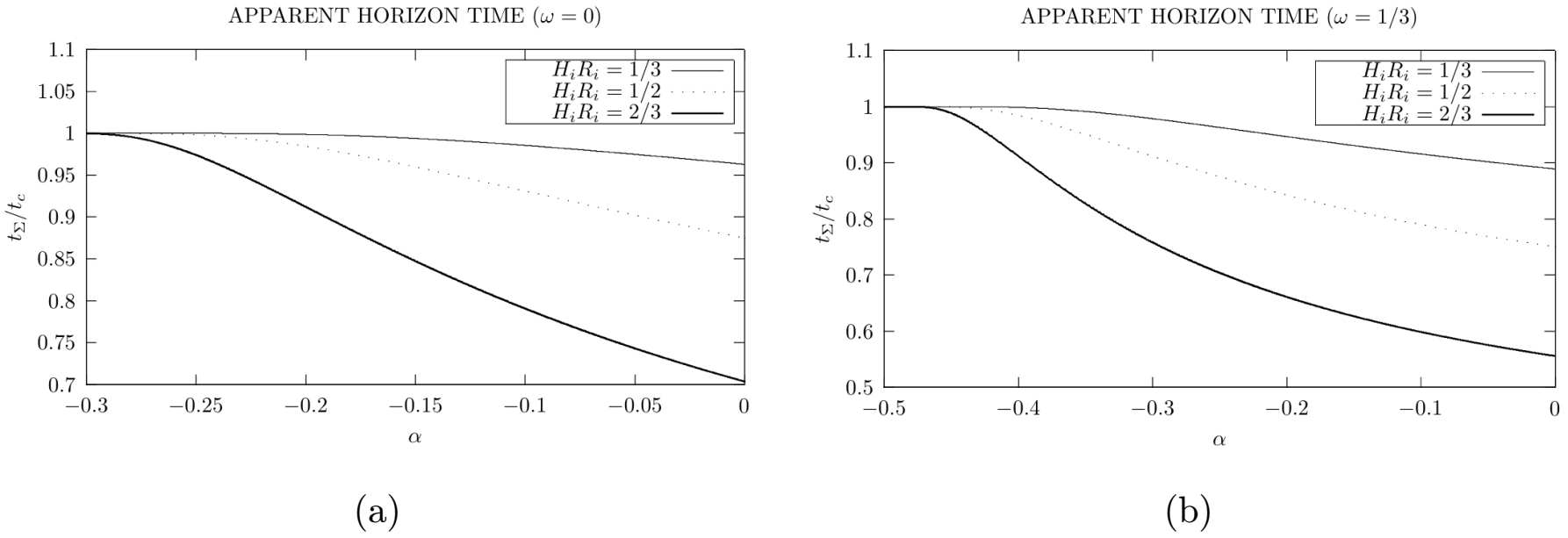

Fig. 3. For minors values of $\alpha$, the effective mass becomes negative, and the corresponding singularities are naked — (a) The dimensionless ratio $t_\Sigma/t_C$ as a function of the parameter $\alpha$ [see (24)]. As in the previous figures, we display the behavior for dust (first panel) and radiation (last panel) cases. For a fixed initial condition ($H_{\mathrm{i}}R_{\mathrm{i}}$), the formation of the horizon is delayed for values of $\alpha$ as long as the condition in (25) is satisfied. (b) The same result presented in 3a: dimensionless ratio $t_\Sigma/t_C$ as a function of the parameter $\alpha$ [see (24)] no caso com radiao ($\omega = 1/3$).

From there, it is possible to delimit the reason

$$\frac{t_\Sigma}{t_C} = 1 - (R_{\mathrm{i}}H_{\mathrm{i}})^{3(1+\omega)(1+\alpha)/[3(1+\omega)(1+\alpha)-2]} \tag{24}$$

from which we conclude that the value $t_\Sigma$ is strongly related to $\alpha$; and $t_\Sigma < t_C$: the product of the collapse is a BH.

Consider $0 < R_{\mathrm{i}}H_{\mathrm{i}} < 1$, $t_\Sigma/t_C > 0$ only when the exponent of (24) is greater than zero; or

$$\alpha > -1 + \frac{2}{3(1+\omega)}. \tag{25}$$

Figure 3 illustrates $t_\Sigma/t_C$ as a function of $\alpha$ for the creation of radiation and matter to 4 different values of $H_iR_i$. When (25) becomes an equality, that is, for $\alpha = -1/3$ (dust) and $\alpha = -1/2$ (radiation), we see that $t_\Sigma = t_C$.

## 4.1. *Mass of black holes*

Likewise, another important physical quantity is the mass function that furnishes the total mass inside the surface with radius $r$ at time $t$. Originally, Cahill and McVittie[17] wrote such a function for a particular reference system that here takes the form

$$M(t,r) = \frac{1}{2}R(1 + R_{,\alpha}R_{,\beta}g^{\alpha\beta}) = \frac{1}{2}R\dot{R}^2 \,. \tag{26}$$

Then

$$M(t_\Sigma, r_\Sigma) \equiv M_{\mathrm{BH}} = \frac{1}{2}R_i^3 H_{\mathrm{i}}^2 (R_{\mathrm{i}}H_{\mathrm{i}})^{\{[3(1+\omega)(1+\alpha)-3]/[1-(3/2)(1+\omega)(1+\alpha)]\}}. \tag{27}$$

In Fig. 4 we outline the relationships between the masses of black holes and $\alpha$, both in the radiation scenario and in the matter scenario, for three different values of $H_iR_i$. When $t_\Sigma = t_c$ the corresponding effective mass goes to zero.

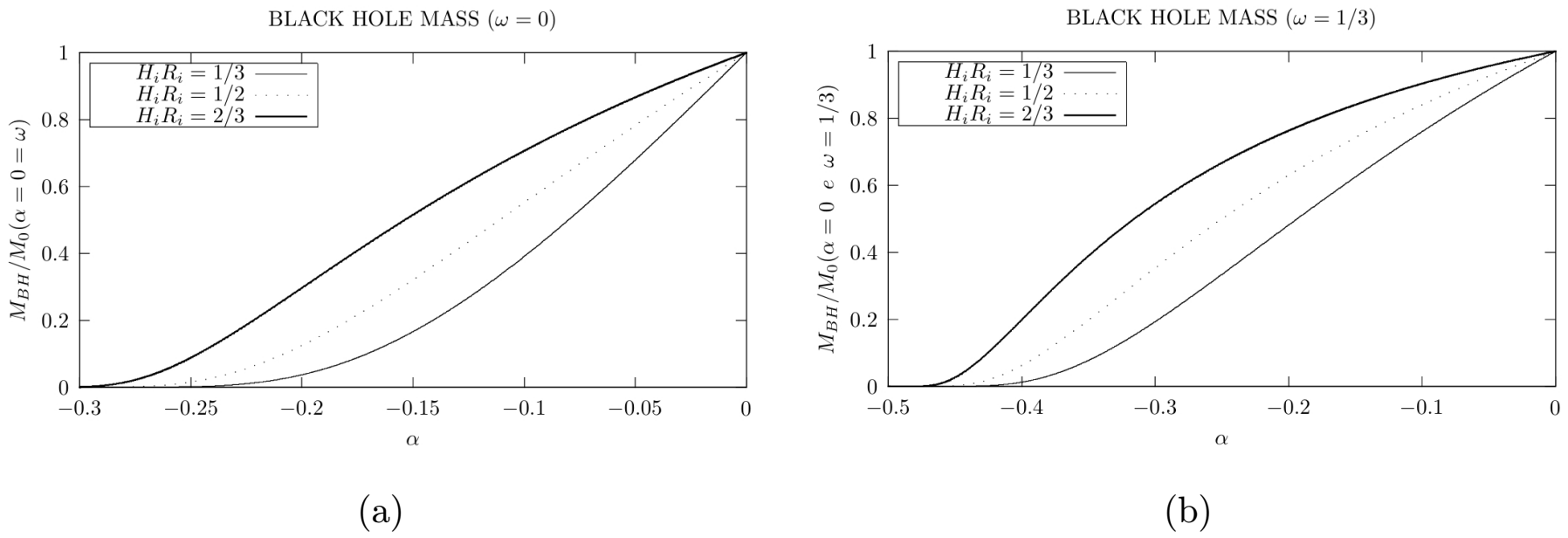

Fig. 4. (a) Here the result was used $M_0(\alpha = 0 = \omega) = (1/2)R_{\mathrm{i}}^3H_{\mathrm{i}}^2$. (b) Here $M_0(\alpha = 0 \text{ and } \omega = 1/3) = (1/2)R_{\mathrm{i}}^2H_{\mathrm{i}}$.

Here, we see the ratio between the mass of the BH formed and the mass of a pure fluid versus the parameter $\alpha$. As in the other plots, we also consider separately the radiation case plus creation (first panel) and the dust case plus the creation (second panel). For a fixed value of the product $H_iR_i$, we see that the BH mass not only is heavily dependent on the parameter $\alpha$, but also increases for higher values of $\alpha$ satisfying the constraint given by (25). All these results are based on Ref. 17.

It is worth mentioning here that the results presented are of exactly the same order as those in Ref. 16. There, instead of investigating the action and influence of creation on gravitational collapse, the decay of the vacuum is investigated.

## 5. Concluding Remarks

Here, we have studied the gravitational collapse of a internal spherically symmetric region of a star (with finite radius) filled by a homogeneous and isotropic fluid endowed with creation. Two cases were analyzed in more detail: pressureless matter ($\omega = 0$) and radiation ($\omega = 1/3$). We stress that all the curvature effects were neglected while phenomenological matter creation rate $P_c$ was assumed to obey the relation $\Gamma = 3\alpha H$. Analytical results describing the evolution of the core collapse star were derived and the influence of matter creation on the BH formation was also discussed. It was found that the final stages of the gravitational collapse depend heavily on the values assumed by the $\alpha$ parameter. In particular, for all any positive value of the $\omega$ parameter, the collapsing process is delayed by the creation component (see Figs. 1 and 2).

However, the condition constraining the formation of the event horizon changes for distinct values of $\omega$ [see (25) and Fig. 4]. In particular [from the same (25)], for radiation, the formation of a BH is allowed for $\alpha > -1/2$ while for a dust fluid the condition is $\alpha > -1/3$.

The critical value $\alpha = -1 + 2/[3(1 + \omega)]$ defining the boundary between BHs and naked singularities implies that the total mass is zero. It should be stressed, however, that such an effect is not related to any dynamical mass evaporation process, like Hawking radiation. It is closely related with the creation pressure.

Finally, it should be remarked that the hypothesis of homogeneity and isotropy of the spacetime of the collapsing star is the main caveat of the proposed model, since the pressure should vanish at the boundary, in order to obtain a smooth matching with the Schwarzschild — de Sitter solution outside the star.

## Acknowledgments

I am very grateful to an anonymous referee whose questions and comments contributed in improving the paper.

## ORCID

S. R. G. Trevisani https://orcid.org/0000-0001-7281-5629